\documentclass[9pt,twocolumn,twoside]{pnas-new}

\articletype{}

\templatetype{pnasresearcharticle} 
\setboolean{displaywatermark}{false}

\begin{document}
\nolinenumbers

\title{Body language reveals mental workload through directed brain-body coupling}

\author[a,1,2]{Marta Lagomarsino}
\author[b,1]{Valentina Cesari}
\author[b]{Jacopo Elettari}
\author[b]{Jia Liu}
\author[c]{Alberto Ranavolo}
\author[b]{Davide De Tommaso}
\author[a]{Marta Lorenzini}
\author[b,d,3]{Agnieszka Wykowska}
\author[a,3]{Arash Ajoudani}

\affil[a]{Human-Robot Interfaces and Interaction (HRII) Unit, Istituto Italiano di Tecnologia, Via S.Quirico 19d, Genoa, 16163, Italy.}
\affil[b]{Social Cognition in Human-Robot Interaction (S4HRI) Unit, Istituto Italiano di Tecnologia, Via Enrico Melen 83, Genoa, 16152, Italy.}
\affil[c]{Department of Occupational and Environmental Medicine, Epidemiology and Hygiene, Istituto Nazionale per l’Assicurazione contro gli Infortuni sul Lavoro (INAIL), Monte Porzio Catone, Rome, 00078, Italy.}
\affil[d]{Hans-Fischer Senior Fellow, Institute for Advanced Study, Technical University of Munich, Lichtenbergstrasse 2 a, Garching, D-85748, Germany.}

\leadauthor{Lagomarsino}

\significancestatement{
Mental workload is typically studied through neural measures in highly constrained laboratory settings or inferred from task performance. Our study revealed that increasing perceptual load reorganises spontaneous body language dynamics and their relationship with neural activity. Correlation and information-theoretic analyses revealed structured associations and distinct directional dependencies between brain and body dynamics, with directional coupling strengthened under high perceptual demand. 
These findings identify upper-body kinematics as a potential observable marker of perceptual workload. More broadly, our approach provides a quantitative framework for studying coordinated brain-body dynamics during cognition and supports future research toward workload monitoring in more naturalistic settings.}

\authordeclaration{No competing interests to declare.}
\equalauthors{\textsuperscript{1}M.La.(Marta Lagomarsino) contributed equally to this work with V.C. (Valentina Cesari). \textsuperscript{3}A.W. (Agnieszka Wykowska) contributed equally as a senior author to this work with A.A. (Arash Ajoudani).}
\correspondingauthor{\textsuperscript{2}Corresponding author: E-mail: marta.lagomarsino@iit.it}
\authorcontributions{
M.La., J.E., J.L., D.D.T., M.Lo., A.W., and A.A. designed the experiment;
M.La., J.E., and J.L. collected the data;
M.La. and V.C. developed the body-language and EEG markers, respectively, and analysed the data;
M.La. and V.C. wrote the original manuscript;
all authors interpreted the results and reviewed the manuscript;
A.W. and A.A. supervised the research and acquired funding.
}


\begin{abstract}
Mental workload affects performance and well-being, yet its continuous and non-invasive assessment during naturalistic tasks remains an open challenge. In this paper, we investigated whether spontaneous upper-body kinematics provide observable behavioural markers of perceptual workload and how these markers relate to neural activity. Participants performed a visual-search task involving physical objects under experimentally manipulated perceptual load, while electroencephalographic activity and upper-body kinematics were simultaneously recorded. 
High perceptual load increased subjective workload and selectively raised occipito-parietal beta-band activity during visual search. It also reshaped body-language dynamics by increasing head-movement and attentional variability, promoting forward-leaning postures, and reducing arm activity. Interestingly, significant associations between brain and body responses emerged under high perceptual load, specifically involving the independently identified load-sensitive neural marker, whereas no associations were found under low load. 
An information-theoretic analysis using transfer entropy further identified asymmetric directed dependencies: neural activity predominantly preceded changes in head kinematics and attentional orientation, whereas postural changes preceded neural markers of load. These findings show that increasing perceptual demand is expressed through coordinated and temporally structured brain-body dynamics. They also identify spontaneous upper-body kinematics as a potential non-invasive behavioural marker of perceptual workload, supporting future approaches for monitoring workload beyond conventional laboratory measures. 
\end{abstract}

\doi{\url{doi/10.1073/XXXXXXXXXX}}

\maketitle
\thispagestyle{firststyle}
\ifthenelse{\boolean{shortarticle}}{\ifthenelse{\boolean{singlecolumn}}{\abscontentformatted}{\abscontent}}{}

\Firstpage

\Endparasplit

Mental workload is emerging as a major health challenge in modern human activity, both at work and in daily life \cite{who2022mental, who2021comprehensive}. As many physically demanding tasks become automated or partially assisted, human operators experience a decrease in physical effort, but instead are increasingly expected to monitor complex environments, process large amounts of information, and make timely decisions. This shift places sustained demands on cognitive processes, with direct consequences for performance, well-being, and safety. Indeed, excessive mental workload has been linked to errors, fatigue, and the growing societal burden of common mental disorders \cite{steel2014global}. 

Despite the critical impact of mental workload, a continuous and non-invasive measurement method for real-world settings has not yet been fully developed or validated.
The most common approaches in real-world settings rely on subjective self-reports and workload questionnaires \cite{rubio2004evaluation}, which suffer from several limitations including response biases, variability in individual perception, and the inability to capture dynamic fluctuations of cognitive demand over time. On the other hand, laboratory-based studies exploit physiological measures such as electroencephalography (EEG) \cite{antonenko2010using}, heart rate variability (HRV) \cite{hughes2019human}, or galvanic skin response (GSR) \cite{critchley2002electrodermal}. These measures have provided detailed information about mental effort and valuable insights into the mechanisms affected by perceptual load. 
However, their applicability outside laboratory settings is limited due to wearability constraints, sensor drift, movement artefacts, and complex signal processing pipelines. As a result, current approaches primarily detect the impact of mental workload offline and over aggregated long-time windows, rather than providing accessible, continuous and online indicators of how workload unfolds during ongoing activity in real-world settings. 

Moreover, mental workload is not a unitary construct but arises from multiple interacting processes. To understand this heterogeneous phenomenon and advance its monitoring and mitigation, it is necessary to first focus on well-defined components of cognitive demand and then study their interconnections. Among these, perceptual load is particularly critical, as perceptual processing is capacity-limited and operates on all incoming sensory information, potentially leading to overload in an involuntary and automatic manner \cite{lavie_perceptual_1995,lavie_distracted_2005}.  

Laboratory studies have extensively investigated perceptual load using paradigms such as visual search tasks \cite{Lavie1997OnTE}, feature discrimination tasks \cite{schwartz_attentional_2005}, perceptual degradation manipulations \cite{Lavie2003}, and dual-task paradigms \cite{Rees1997}. 
These studies have demonstrated that perceptual load is reliably reflected in neural activity, often measured through EEG to assess load-dependent modulation of sensory processing \cite{parks_steady-state_2011, parks_enhancement_2013}, or through functional neuroimaging to identify load-related activity across sensory and attentional networks \cite{lavie_distracted_2005}. In particular, load-related neural modulations have been linked to oscillatory mechanisms supporting sensory gating and sustained task engagement, especially within alpha and beta frequency bands \cite{donner_buildup_2009, engel_beta-band_2010, foxe_role_2011-1, jensen2010shaping}. 

However, these approaches provide a partial view of perceptual load, as they focus predominantly on neural responses measured in highly constrained, controlled, and unnatural experimental settings. In most paradigms, tasks are unnatural, as they involve static visual displays presented on computer screens and discrete responses, in which body movement is restricted or treated as noise \cite{lavie_blinded_2014}. Even when motor behaviour is analysed, as in dual-task paradigms, movements are protocol-driven rather than spontaneous and are typically averaged across conditions. 
This limitation is particularly relevant in light of embodied cognition theories, which propose that posture, gesture, and movement are integral components of cognitive processing \cite{wilson2002six, barsalou2008grounded, zou2025synergy}. According to these frameworks, body language actively participates in regulating perception, attention, and action, implying that mental workload should be reflected not only in neural activity but also in the spontaneous bodily behaviour. Under cognitive challenge, patterns of whole-body movement may therefore emerge as observable behavioural manifestations of cognitive states.  
\cite{karg2013body, lagomarsino_online_2022}. Despite these postulated links between spontaneous body language and mental workload, direct empirical evidence remains limited. Existing studies linking body-language dynamics to mental workload are scarce, largely qualitative, and rarely quantified at high temporal resolution \cite{lorenzini_ergonomic_2022}. Moreover, body-language patterns are rarely analysed jointly with neural activity, and the temporal dynamics of brain-body interactions under mental workload remains unknown. 

In this study, we address these limitations by introducing a perceptual load paradigm that combines controlled experimental manipulation with naturalistic interaction and physical objects, thereby preserving experimental control while retaining key features of real-world perceptual demands. In our study, participants performed an object-based visual search task in which perceptual load was manipulated through the visual heterogeneity of distractors, enabling the analysis of spontaneous body-language dynamics that were not required for task completion. During task execution, we simultaneously recorded neural activity using EEG and captured head and upper-body movements using camera-based motion tracking. EEG was analysed to identify a ground-truth neural measure of perceptual load, whereas motion tracking enabled the investigation of whether spontaneous body-language dynamics provide an accessible and continuous behavioural expression of mental demand.
This multimodal analysis enabled us to investigate whether spontaneous body language constitutes an observable and quantifiable information channel through which mental workload, as detected by EEG and manipulated by the design, is continuously expressed. 
Moreover, we examined whether body-language patterns emerging under perceptual load mirror neural processing and what the temporal dynamics are between the two that compensate for increased effort, or anticipate the onset of overload. 
To quantify these interactions, we introduced an information-theoretic framework that characterises the information conveyed by body-language dynamics and the information shared and directed between neural and behavioural signals. By exploiting mutual information and transfer entropy, we moved beyond correlation-based analyses and captured nonlinear dependencies, temporal structure, and directionality of information flow. 


\section*{Results}
\label{results}

\begin{figure*}[t!]
    \centering
    \includegraphics[width=0.8\linewidth]{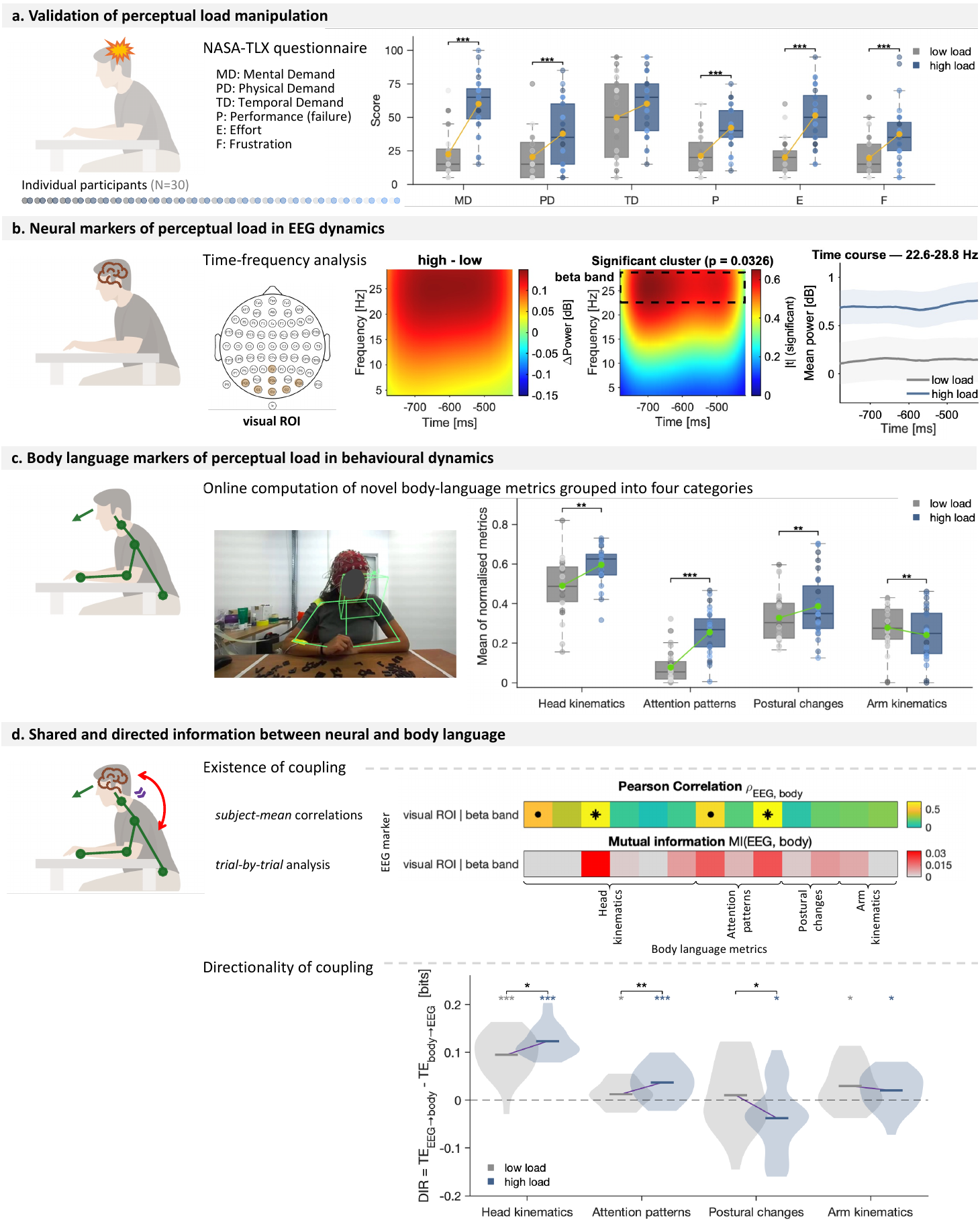}
    \caption{\textbf{Neural and behavioural markers of perceptual load and their information-theoretic coupling.}
    \textbf{a.} Validation of the perceptual load manipulation using the NASA-TLX questionnaire, showing significantly higher perceived workload in the high-load condition.
    \textbf{b.} Time-frequency EEG analysis identified increased beta-band power over occipital-parietal regions as a neural marker of perceptual load.
    \textbf{c.} Upper-body movements were captured using camera-based motion tracking, and 
    body-language metrics were computed online and grouped into four categories. 
    Category-level distributions differ systematically between \textit{low-} and \textit{high-load} conditions across participants.
    \textbf{d.} Neural-behavioural coupling was first tested with subject-mean correlations and further investigated using information-theoretic measures. Mutual information (MI) quantifies shared information between EEG markers and body-language metrics, while transfer entropy (TE) estimates the directionality of information flow. Results reveal bidirectional coupling associated with perceptual load, with predominant neural-to-behavioural transfer for head kinematics and attention patterns, and behavioural-to-neural transfer for postural changes.}
    \label{fig:results_overall}
\end{figure*}

Can human body language patterns reveal perceptual load, preceding, mirroring, or following neural markers of cognitive demand? 
To address this question, we manipulated perceptual load in a visual-search task including physical objects in which participants performed real object manipulation. Each trial consisted of three sequential stages: \textit{encoding} of the target stimulus displayed on a monitor, \textit{visual search} for the corresponding object among distractors on a table placed in front of participants, and a \textit{grasp-and-place} action in which the selected object was picked up and placed in a container. 
Perceptual load was manipulated by varying distractor visual heterogeneity while keeping the number of objects constant, thereby defining two experimental sessions: \textit{low perceptual load}, with uniform distractors, and \textit{high perceptual load}, with heterogeneous distractors. 
During the task, a camera-based motion-tracking system continuously monitored upper-body movements to characterise body-language dynamics. In parallel, EEG was acquired to capture neural markers of perceptual load, and participants reported perceived workload through a standard questionnaire at the end of each session. These measures provided complementary behavioural metrics, neural reference markers and self-assessments of mental workload.

By proposing an information-theoretic framework, we quantified both the information conveyed by body-language patterns and the information shared and directed between neural and behavioural dynamics, uncovering body language as an accessible and continuous expression of perceptual load. Our investigation proceeded in four steps. First, we verified that the perceptual load manipulation was effectively experienced by participants (\autoref{fig:results_overall}a). Second, we identified neural markers associated with increased perceptual load in EEG activity (\autoref{fig:results_overall}b). Third, we defined and extracted continuous body-language metrics and identified those modulated by perceptual demand independently of neural markers (\autoref{fig:results_overall}c). Finally, we analysed the coupling between neural and behavioural dynamics, quantifying the directionality and temporal relationships of information flow between brain and body signals (\autoref{fig:results_overall}d).

\subsection*{Perceptual load is successfully manipulated and neurally encoded}
\label{sec:results:eeg}

To verify that the experimental manipulation effectively modulated perceptual load, we first examined participants' subjective workload ratings using the NASA-TLX questionnaire (\autoref{fig:results_overall}a). Statistical tests revealed significantly higher perceived workload in the high-load condition across all NASA-TLX dimensions after False Discovery Rate (FDR) correction (all $p<0.05$ over $N=30$ individual participants\footnote[1]{Note that thirty participants took part in the experiment. Due to tracking loss and data artefacts, $N=25$ participants were included in the EEG analyses and $N=28$ in the behavioural analyses. Only participants with complete datasets ($N=23$) were included in the EEG-behavioural coupling analyses.}), except for the perceived temporal demand ($p=0.07$). In particular, mental demand and effort showed the largest increases under \textit{high load} (mean difference = 7.80 and 6.48, respectively), accompanied by higher physical demand (mean difference = 3.88), 
and frustration (mean difference = 3.38), and lower perceived performance (mean difference = 4.04). These results confirm that the manipulation robustly increased 
subjectively experienced load.

We then examined whether perceptual load was reflected in neural dynamics. Time-frequency analysis of EEG activity was performed within a fixed time window extracted from the end of each task phase across a priori-defined regions of interest (visual, motor/grasp, visuomotor, and frontal) and across the theta, alpha, and beta frequency bands.  
A significant load-dependent modulation emerged, as expected, during the \textit{visual-search} phase (\autoref{fig:results_overall}b). 
Specifically, high perceptual load elicited a significant increase in beta-band power within occipito-parietal visual regions in the time window preceding \textit{visual-search} completion ($p=0.033$). 
From left to right, \autoref{fig:results_overall}b shows: (i) the time-frequency difference map between \textit{high-} and \textit{low-load} conditions (high - low), revealing increased oscillatory power under high perceptual load; (ii) the statistical map obtained from the cluster-based permutation test, highlighting a significant cluster ($p=0.033$) within the high-beta frequency range ($22.6$-$28.8$ Hz), with dashed lines indicating its temporal and spectral boundaries; and (iii) the time course averaged across the significant frequency band, illustrating consistently greater beta-band power in the high-load condition. Shaded regions denote the Standard Error of the Mean (SEM).
This effect was confined to the high-beta frequency range of the visual ROI and was not observed in grasp, visuomotor, or frontal ROIs ($p=0.376$, $p=0.390$, and $p=0.445$, respectively, as shown in the plots in the SI Appendix).

No significant load-related differences in oscillatory activity were detected during the \textit{encoding} phase or the \textit{grasp-and-place} phase (see SI Appendix). These findings indicate that perceptual load is selectively encoded in occipito-parietal beta-band activity during \textit{visual search}, identifying this signal as the neural marker of perceptual demand used in subsequent analyses.

\subsection*{Body language is systematically shaped by perceptual load}
\label{results:body_language}

Using camera-based motion-tracking tools, we continuously monitored participants' head pose and upper-body movements throughout the task. From these signals, we extracted a set of novel body-language metrics computed online and grouped into four behavioural categories: head kinematics, attention patterns, postural changes, and arm kinematics. 
Each metric was derived as a continuous time series over the duration of each trial and quantified also using entropy-based measures to capture the amount of information conveyed by body movements (more details in the Materials and Methods section). Specifically, Shannon entropy $H$ was computed within sliding temporal windows over pose signals to quantify the variability and informational richness of body-language dynamics. 

We focused the analysis on the \textit{visual search} phase of the task, as hypothesised and also identified as the most relevant by EEG analysis. We examined whether perceptual load modulated these behavioural dynamics. Metrics were averaged within each participant and compared between \textit{low-} and \textit{high-load} conditions.

\begin{figure}[t!]
    \centering
    \includegraphics[width=\linewidth]{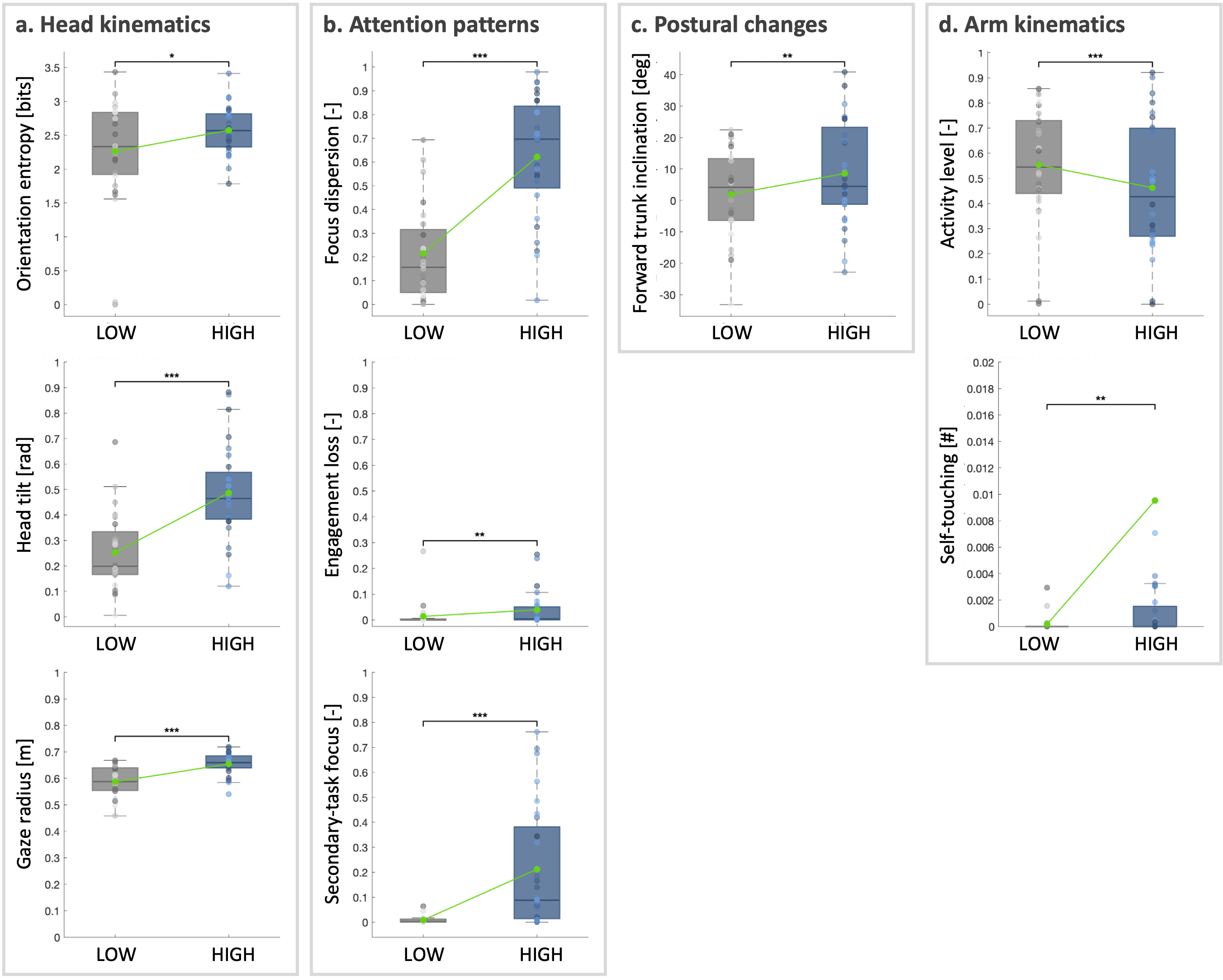}
    \caption{\textbf{Body-language metrics modulated by perceptual load.}
    Representative body-language metrics from each behavioural category, extracted from upper-body tracking during the visual-search task: \textbf{a.} head kinematics, \textbf{b.} attention patterns, \textbf{c.} postural changes, and \textbf{d.} arm kinematics. Each panel shows the distribution of subject-level averages for \textit{low-load} (grey) and \textit{high-load} (blue) conditions across participants ($N=28$). Points denote individual participants, box plots indicate median and interquartile range, and green markers indicate condition means. 
    }
    \label{fig:bl_metrics}
\end{figure}

At the category level, aggregated and normalised body-language metrics showed systematic modulation by perceptual load (\autoref{fig:results_overall}c), with significant effects observed for head kinematics ($p=0.005$), attention patterns ($p<0.001$), postural changes ($p=0.005$), and arm kinematics ($p=0.0005$). A more detailed view of representative metrics that were significantly modulated by load within each category is provided in \autoref{fig:bl_metrics}, while plots of non-significant metrics are reported in the SI Appendix.

\paragraph*{a. Head kinematics}
Perceptual load significantly increased the entropy of head orientation, denoted as orientation entropy metric, indicating more variable head rotations during \textit{high-load} trials ($N=28$\footnotemark[1], $p=0.034$; \autoref{fig:bl_metrics}a). In addition, head tilt relative to the calibrated resting posture\footnote[2]{Before the experiment, participants were instructed to remain at rest in an upright seated posture to record a nominal body configuration. During this phase, the mean and standard deviation of fluctuations in camera-extracted keypoints were computed and subsequently used for signal filtering.} increased significantly under \textit{high load} ($p<0.001$; \autoref{fig:bl_metrics}a). Same significant trend was detected for the gaze radius, and the gaze radius metric, measuring the dispersion of the intersection of head direction with the table region containing the target objects ($p<0.001$; \autoref{fig:bl_metrics}a).
By contrast, other head-based metrics, including head position entropy ($p=0.316$), gaze entropy ($p=0.401$), and gaze fractal dimension ($p=0.837$), did not differ significantly between conditions, although both showed a trend towards increased variability under higher perceptual demand.

\paragraph*{b. Attention patterns}
Attention metrics were computed from predefined areas of interest corresponding to task-relevant locations in the environment (i.e., instruction monitor, target objects, and container for object placement). Under \textit{high perceptual load}, participants showed a significantly larger dispersion of attentional focus towards the primary task area ($p<0.001$; \autoref{fig:bl_metrics}b). At the same time, engagement loss, defined as the proportion of time during which head orientation was not directed toward task-relevant areas, increased significantly ($p=0.001$; \autoref{fig:bl_metrics}b). Time spent checking the container position for subsequent object placement also increased with load ($p<0.001$; \autoref{fig:bl_metrics}b). 

\paragraph*{c. Postural changes}
Metrics derived from upper-body keypoints revealed systematic posture adaptations under perceptual load. In particular, trunk inclination relative to the calibrated seated posture increased significantly under \textit{high load}, reflecting a shift toward a more forward-leaning posture ($p=0.007$; \autoref{fig:bl_metrics}c). Almost two-thirds of the participants also showed increased lateral trunk inclination, although this trend did not reach statistical significance ($p=0.142$). 

\paragraph*{d. Arm kinematics}
Arm movement dynamics also changed with perceptual load. The overall activity level, quantified as the displacement of arm keypoints in a sliding window, decreased significantly under \textit{high load} ($p=0.0004$; \autoref{fig:bl_metrics}d), suggesting motor slowdown or freezing under increased perceptual demand. Self-touching behaviour, defined as occurrences of hand-head proximity below a threshold distance, showed a significant increase with perceptual load ($p=0.009$; \autoref{fig:bl_metrics}d).

\subsection*{Brain-body language coupling emerges under high perceptual load}
\label{results:coupling}

Having independently identified neural and behavioural markers modulated by perceptual load, we next investigated whether these signals are jointly associated and reveal a brain-body response to perceptual demands.

\begin{figure}[b!]
    \centering
        \includegraphics[width=0.8\linewidth]{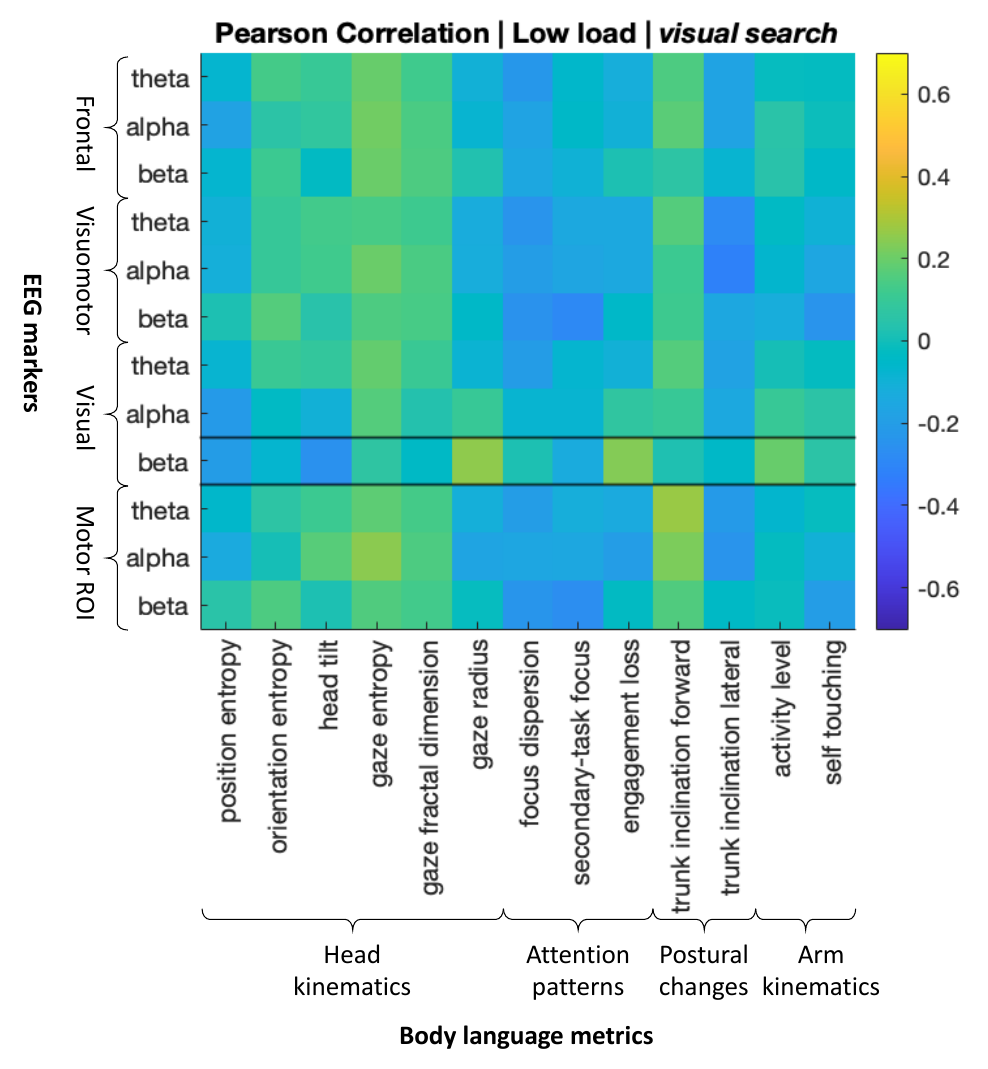}
        \includegraphics[width=0.8\linewidth]{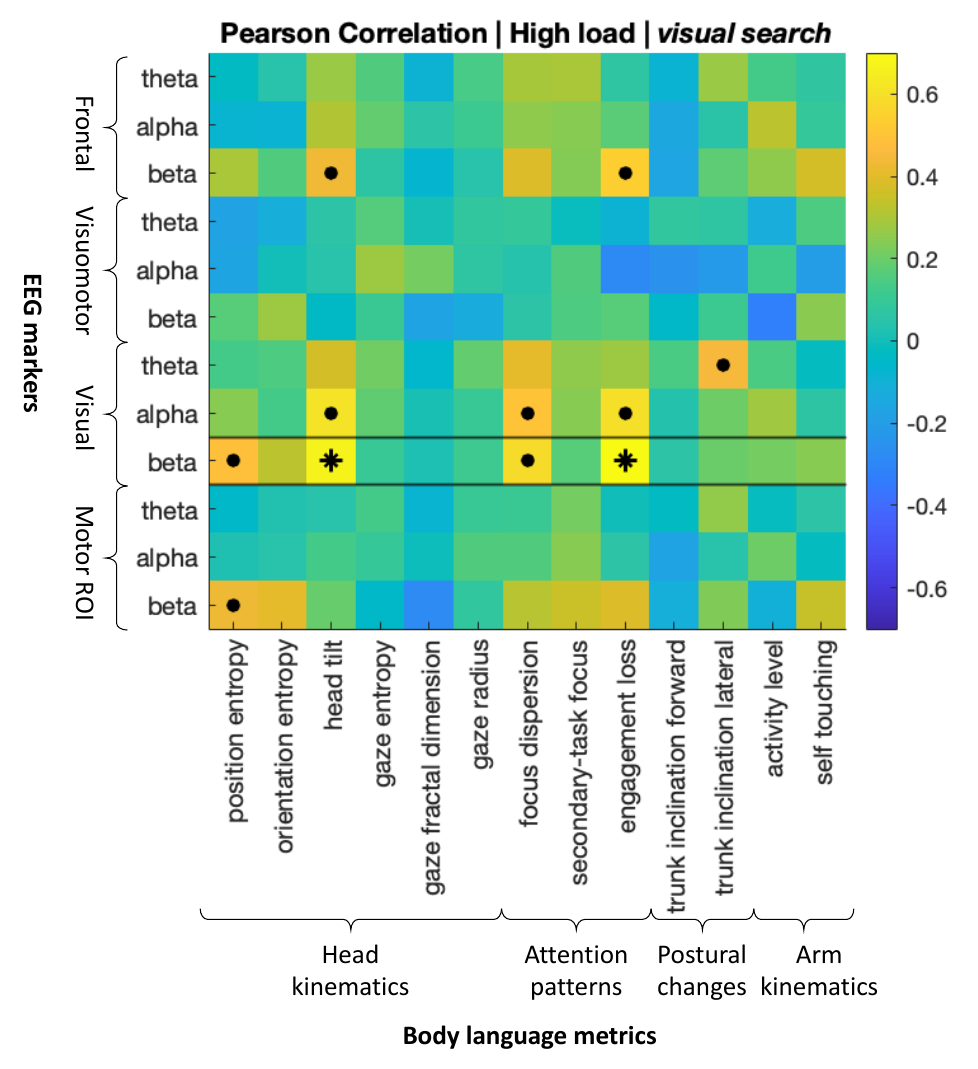}
    \caption{\textbf{Brain-body correlations under perceptual load.}
    Heatmaps show Pearson correlations between EEG markers from different ROIs and frequency bands (rows) and body-language metrics grouped across behavioural categories (columns), computed on subject-level averages ($N=23$) during the \textit{visual search} phase under \textit{low} (top) and \textit{high} (bottom) \textit{perceptual load}. Correlations are weak/absent in \textit{low load} but become prominent in \textit{high load}, particularly involving the visual beta band, the identified neural marker of perceptual demand. Black dots indicate significant correlations and asterisks denote correlations that remain significant after FDR correction for multiple comparisons.}. 
    \label{fig:correlations}
\end{figure}

First, we examined the relationship between EEG activity and body-language metrics at the level of each individual participant. Specifically, we computed Pearson correlations between participant-mean neural and behavioural metrics separately for the \textit{low-} and \textit{high-load} conditions. 
Strikingly, several positive brain-body correlations emerged only under \textit{high perceptual load}, whereas correlations were very weak or absent under \textit{low load} (black dot, $p<0.05$, \autoref{fig:correlations}). After controlling for multiple comparisons using False Discovery Rate (FDR) correction, significant associations remained exclusively for beta-band activity in the occipital-parietal region (visual ROI, beta band) during the \textit{visual search} phase (black asterisks), specifically with head tilt ($r=0.67$, FDR-corrected $p=0.037$) and engagement loss ($r=0.70$, FDR-corrected $p=0.034$). This EEG marker had been identified by the above time-frequency analysis as the selective neural marker encoding perceptual load (\autoref{fig:results_overall}b). Notably, the correlation coefficients involving this neural marker were consistently positive, suggesting that stronger perceptual-load-related beta activity tended to be associated with more pronounced body language manifestations.
Based on these results, subsequent analyses focused on beta-band power in the occipital-parietal region during the \textit{visual search} phase and its relationships with body language metrics (\autoref{fig:results_overall}d).

\begin{figure}[t!]
    \centering
    \includegraphics[width=\linewidth]{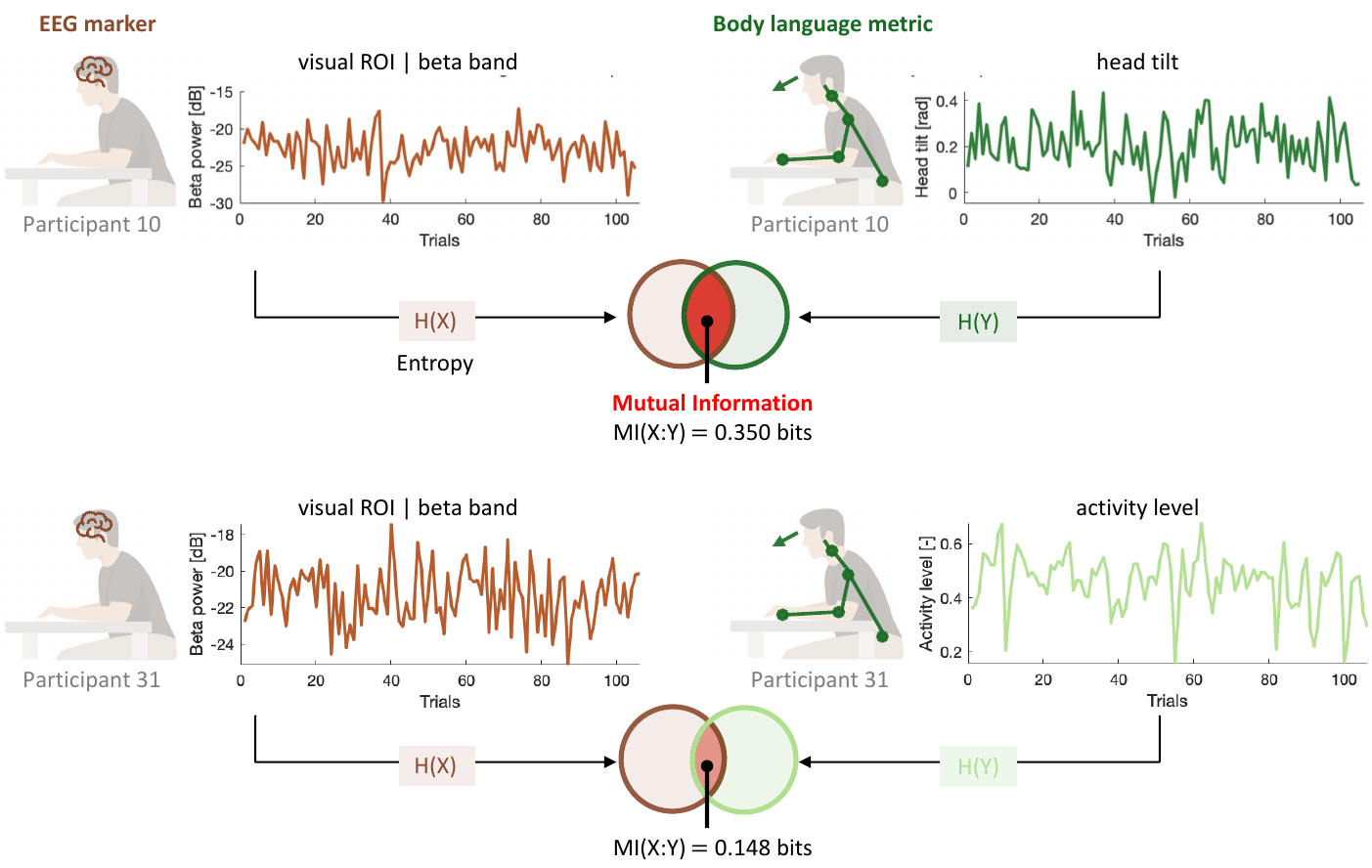}
    \caption{\textbf{Mutual information analysis between neural and body-language signals.} Example of trial-wise coupling between an EEG marker of perceptual load (visual ROI beta-band power) and two body-language metrics (head tilt in the upper row and activity level in the bottom row) during \textit{visual-search} in two representative participants. The entropy of each signal ($H(X)$ and $H(Y)$) and their shared information are quantified through Mutual Information (MI), which captures statistical dependencies beyond linear correlations.}
    \label{fig:MI}
\end{figure}

While correlation analysis provides an initial global view of brain-body relationships, it is inherently limited to predominantly linear dependencies and, since it is usually computed on participant means, collapses signal dynamics. Such averaging may obscure dependencies when neural-behavioural coupling is nonlinear, saturating, or present only in subsets of trials.
To overcome these limitations, we quantified EEG-body language coupling using Mutual Information (MI) \cite{shannon1948mathematical}, an information-theoretic measure that captures any statistical dependence between variables, including nonlinear relationships. MI was computed across trials between beta-band EEG activity in the visual ROI and each body-language metric, preserving trial-to-trial variability while being more robust to noise. 
Illustrative examples of this analysis are shown in \autoref{fig:MI}. For example, in participant 10, trial-wise fluctuations in beta-band activity within the visual ROI and head tilt showed substantial shared information (MI=0.350 bits), whereas in participant 31, visual ROI beta activity and the activity-level metric exhibited weaker coupling (MI=0.148 bits).   
Across all participants, MI estimates provided a complementary descriptive characterisation of trial-level EEG–body dependence (\autoref{fig:results_overall}d) and were subsequently used as the conceptual basis for examining directional temporal dependencies. 

\subsection*{Brain-body coupling exhibits directionality and temporal structure} 
\label{results:directionality}

Once the presence of neural-behavioural coupling under perceptual load was established, we next asked whether this interaction exhibits a preferred direction of information flow. In particular, we investigated whether changes in neural activity precede body-language adaptations, or vice versa, or whether these processes are concomitant.

\begin{figure}[t!]
    \centering
    \includegraphics[width=\linewidth]{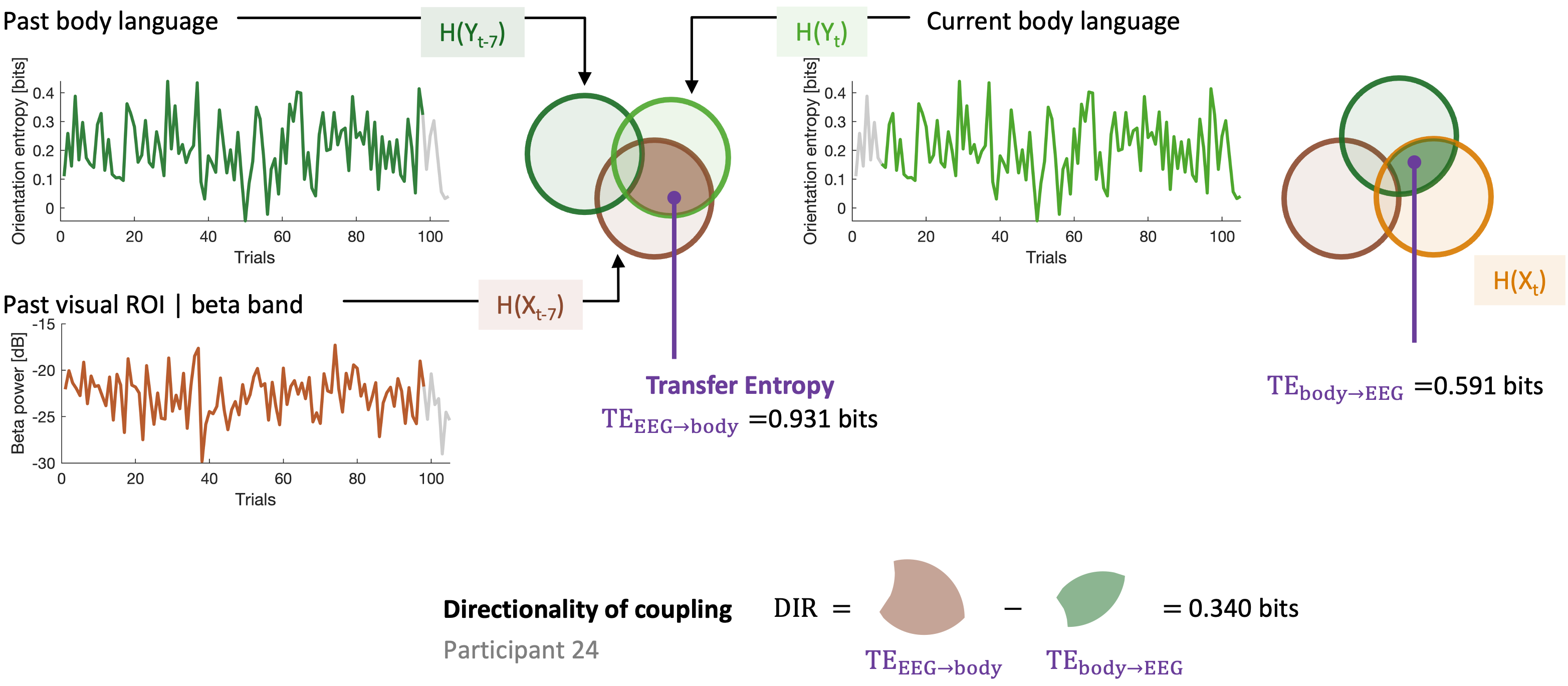}
    \caption{\textbf{Transfer entropy analysis reveals the directionality of brain-body coupling.} Example of directional interactions between trial-wise EEG activity (visual ROI beta-band power) and body-language metric (orientation entropy) during \textit{visual-search}. Transfer Entropy (TE) quantifies the information transferred from past states of one signal to the current state of the other beyond its own past. Left, $\text{TE}_{\text{EEG} \rightarrow \text{body}}$ measures how past visual beta activity ($X_\text{t-L}$) predicts current head orientation entropy ($Y_\text{t}$) conditioned on past body-language states ($Y_\text{t-L}$). Right, $\text{TE}_{\text{body} \rightarrow \text{EEG}}$ quantifies the opposite direction of information flow. Directionality of coupling was estimated as the signed difference between the two transfer entropy terms. In this representative participant, coupling was dominated by the EEG-to-body direction.}
    \label{fig:TE}
\end{figure}

To quantify directional interactions, we computed Transfer Entropy (TE) \cite{bossomaier2016transfer}, an information-theoretic measure that captures asymmetric temporal dependencies between signals. Specifically, we estimated the directional information transfer from the neural marker of perceptual load to body-language metrics ($\text{TE}_{\text{EEG} \rightarrow \text{body}}$), and in the opposite direction ($\text{TE}_{\text{body} \rightarrow \text{EEG}}$). 
Directionality was quantified as the signed difference between forward and backward transfer entropy evaluated at the lag where the directional asymmetry was maximal. Positive values, therefore, indicate dominant EEG to body-language influence, whereas negative values indicate dominant body-language to EEG influence.
A representative example of these directional interactions is shown in \autoref{fig:TE}, where past visual ROI activity in the beta band conveyed more information about current body-language metric than vice versa, indicating a predominant neural-to-behavioural information flow.

Violin plots in \autoref{fig:results_overall}d show the distribution of subject-level directionality values ($N=23$) during the \textit{visual search} phase for \textit{low-load} (grey) and \textit{high-load} (blue) conditions across behavioural categories. Under \textit{high perceptual load}, clear and category-specific directional patterns emerged. Head kinematics, attention patterns, and arm kinematics metrics exhibited predominantly EEG$\rightarrow$body-language information flow, with peak $\text{TE}_{\text{EEG} \rightarrow \text{body}}$ values reaching approximately $0.93$ bits. Directionality values were significantly greater than zero in both \textit{low-} and \textit{high-load} conditions for head kinematics with both FDR-corrected $p<0.001$, for attentional patterns with $p=0.044$ and $p<0.001$ in \textit{low-} and \textit{high-load}, respectively, and for arm kinematics with $p=0.021$ and $p=0.033$.
These patterns indicate that variations in neural activity tend to precede corresponding adjustments in head movements, attentional orientation, and arm kinematics. 

In contrast, postural changes metrics showed the opposite directionality in the \textit{high load} condition, with significantly negative directionality values ($p=0.033$), indicating dominant body-language$\rightarrow$EEG information transfer and peak $\text{TE}_{\text{body} \rightarrow \text{EEG}}$ values of approximately $0.89$ bits. This suggests that posture-related behavioural adjustments can precede and potentially anticipate the neural marker of high perceptual load. 

Importantly, directional coupling strength was significantly modulated by perceptual load. Compared with the \textit{low-load} condition, the \textit{high-load} condition showed stronger directional asymmetry for head kinematics (mean difference = $0.028$ bits, $p=0.024$) and attentional patterns (mean difference = $0.024$ bits, $p=0.002$), reflecting enhanced EEG$\rightarrow$body coupling. Conversely, postural changes showed a significant shift toward body-language$\rightarrow$EEG dominance under \textit{high load} (mean difference = $-0.048$ bits, $p=0.024$). No significant load-dependent modulation was observed for arm kinematics ($p=0.489$). 
This indicates that increased perceptual demand strengthens the temporal dynamics of neural-behavioural interactions, leading to directional information flow between brain activity and body language.

\section*{Discussion}
\label{discussion} 

This study investigated whether spontaneous body language dynamics can provide an observable and continuous marker of perceptual load and whether these manifestations mirror, precede, or follow neural markers of mental workload. To this aim, we introduced a controlled yet ecologically valid experimental paradigm and an information-theoretic framework to identify reliable markers of perceptual load in EEG and behavioural signals; and examined their dynamics. 
Our results revealed a structured and directed coupling between brain activity and body language, providing, to our knowledge, the first quantitative evidence that experimentally manipulated perceptual load is jointly reflected in neural activity, spontaneous body language dynamics, and, critically, in their interaction. 
Strikingly, this coupling was found under high perceptual load, while it was weak or absent under low demand. 
Moreover, characterising the directionality of information exchange between neural and behavioural processes provided insight into when and how bodily manifestations of load occur. This work positions body language as an informative and observable expression of increased perceptual demand during task execution and provides a promising framework for future studies assessing whether bodily dynamics merely reflect cognitive demand or actively contribute to its regulation. 

First, we identified a reliable neural marker of perceptual load. In line with our expectations, during \textit{visual search}, beta-band activity in the occipito-parietal visual region selectively differentiated \textit{low-} and \textit{high-load} conditions. The observed increase in occipito-parietal beta power under \textit{high load} likely reflected enhanced stabilisation of visual processing states, supporting sustained attentional engagement and resistance to sensory interference during demanding \textit{visual search}. This finding is consistent with the ``status quo maintenance'' hypothesis \cite{engel_beta_2010}, according to which beta oscillations support the stabilisation of ongoing cognitive and perceptual states by protecting currently relevant information from interference. In the present task, the greater beta activity observed under \textit{high load} may therefore reflect the increased need to maintain attentional focus and resist competition from distracting visual stimuli while searching for target objects. This interpretation is further supported by the concurrent increase in subjective workload ratings, indicating that participants experienced the \textit{high-load} condition as substantially more demanding. 

In parallel, we demonstrated that perceptual load significantly modulated head and upper-body dynamics, inducing spontaneous body language patterns. The \textit{high load} condition was associated with a significant increase in variability of head movements and attentional orientation, more pronounced forward-leaning postures, and reduced arm activity. These behavioural adaptations emerged significantly under high perceptual load and appear to be broadly consistent with previous observations linking visual exploration, posture, and motor behaviour to demanding cognitive and perceptual tasks. 
Specifically, the increased variability in head movements and attentional orientation aligns with active-perception accounts in which perception is shaped by exploratory movements used to sample task-relevant information from the environment \cite{ballard1997deictic}.
Similarly, the tendency to adopt more forward-leaning postures is consistent with previous findings showing that cognitive load modulates postural behaviour \cite{kahya2018increased}. 
Conversely, the reduction in arm activity is in line with motor slowing or transient motor freezing under elevated cognitive demand \cite{potts2024reaching, zhou2023allocation}. 

Having identified neural and body-language markers of perceptual load, we next examined whether these responses were coordinated across individuals. Under high perceptual load, positive correlations emerged between neural activity and body language. Importantly, the associations with head- and attention-related behaviour survived correction for multiple comparisons and selectively involved the neural signal independently identified as sensitive to perceptual load. By contrast, no brain-body associations were identified under low load. These findings indicate that increased perceptual demand is accompanied not only by parallel neural and behavioural changes but also by a structured relationship between the magnitude of these responses across individuals, supporting future investigations of upper-body kinematics as a continuous, non-invasive channel for detecting an increase in mental workload during task performance. A complementary information-theoretic analysis extended this group-level characterisation by retaining trial-to-trial variability and capturing nonlinear dependencies through mutual information.

Beyond shared information, our results showed that brain-body coupling exhibits directionality and temporal organisation. Using transfer entropy, we found that the flow of information between neural activity and body-language dynamics is structured and load-dependent. Head kinematics and attention-related metrics showed predominant EEG-to-body transfer asymmetry, suggesting that fluctuations in cortical processing precede changes in overt orienting behaviour. 
As perceptual processing becomes more demanding and approaches critical limits, neural markers of increased load are followed by changes in head orientation, a broader exploration of task-relevant object location, and less stable attentional focus. In contrast, postural adjustments exhibited the opposite pattern, with behavioural changes preceding neural markers of increased perceptual demand. This temporal differentiation is particularly informative because it suggests that body-language manifestations are not uniformly downstream consequences of neural load, but may reflect distinct components of the brain-body language response to perceptual demand. These findings point to different interacting mechanisms: reactive pathways in which neural fluctuations are associated with subsequent behavioural adaptation \cite{ballard1997deictic}, and anticipatory or regulatory processes in which bodily dynamics may precede subsequent neural responses \cite{hockey1997compensatory,qiu2012body,zimmermann2013body}. 
Interestingly, this directional information transfer between brain and body language responses is strengthened under high perceptual load, suggesting that increasing mental demand may enhance the temporal coordination between neural load markers and task-relevant bodily adjustments. 

These findings may also be potentially framed within embodied and situated accounts of cognition. They align with a broader theoretical shift in cognitive science, as captured by the 4E framework, which encompasses extended, embodied, enactive, and embedded cognition. The 4E model seminally proposes that cognitive processes are not solely restricted to the brain but are deeply rooted in, shaped by, and constituted by the entire body and its interactions with the environment \cite{wilson2002six, clark1998extended, varela1991embodied}. Our results contribute to these theoretical discussions by providing quantitative evidence that perceptual demand is expressed through bidirectional and temporally organised brain-body language coupling. Body language should, in this context, be interpreted primarily as an informative marker of perceptual load. However, it is worth mentioning that our findings do not necessarily imply a strong embodied interpretation. The observed coupling does not, by itself, demonstrate that body language is constitutive of cognition. Rather, it paves the way for future empirical work examining whether body language dynamics merely reflect cognitive processing or whether they may also constrain, scaffold, or contribute to it. 

From a methodological perspective, this work introduces an ecologically grounded framework for studying perceptual load as a multimodal and dynamic phenomenon. 
Unlike traditional studies that examine neural or behavioural measures in isolation, we combined EEG and continuous motion tracking within an ecologically valid task involving manipulation of real physical objects. We further moved beyond correlation-based analyses by applying information-theoretic measures, i.e., mutual information and transfer entropy, to quantify nonlinear dependencies and directional interactions between heterogeneous signals. To the best of our knowledge, this is the first study to introduce such a framework to characterise brain-body information exchange under perceptual load. 
Despite being demonstrated here in the context of perceptual load, the proposed framework is not necessarily specific to visual search. More broadly, it provides a quantitative approach for investigating how information is shared and exchanged between neural and behavioural systems during cognitive processing. This framework may therefore be extended to other components of mental workload, including working memory, decision making, or cognitive control, as well as to broader questions concerning brain-body interactions in naturalistic settings.
A key advantage of this approach is that it allows brain-body language coupling to be characterised not only in terms of whether neural and behavioural signals are associated, but also in terms of how information is organised and exchanged over time. As such, it offers the potential to objectively assess in future studies adopting experimental perturbations (such as constraining posture, limiting head movements, or manipulating visual sampling strategies) whether bodily dynamics simply provides an observable manifestation of perceptual demand or plays a functional (and potentially causal) role in regulating it.

Although the present study uncovers spontaneous body language as a promising marker of perceptual demand, several directions remain open for future investigation. The present analysis was limited to gross body movements derived from head and upper-body tracking. Finer-scale motor behaviours, such as micromovements, fidgeting, or finger dynamics, may provide additional information about cognitive states and should be included in future work. Moreover, although EEG offers high temporal resolution, its spatial resolution remains limited. To reduce this constraint, we adopted region-of-interest and cluster-based analytical approaches that emphasise spatially consistent patterns of activity across neighbouring electrodes rather than isolated channel effects. Nevertheless, future studies could employ source localisation methods or multimodal imaging techniques to more precisely identify the cortical generators underlying workload-related neural dynamics. 
Finally, as mentioned above, future work should examine whether the coupling between the body language and neural activity has a functional role.

In summary, this work advances the study of perceptual load by examining it as an integrated brain-behaviour phenomenon characterised by structured and asymmetric information sharing between neural and bodily systems. Beyond its theoretical contribution, the identification of body-language markers of perceptual load has important practical implications. Body-language monitoring could enable online, non-invasive assessment of cognitive demand in real-world settings, supporting task reorganisation and timely interventions in safety-critical activities such as industrial inspection, quality-control, surveillance, and air traffic control. Moreover, such continuous assessment could provide adaptive systems and human-robot interfaces with online estimates of perceptual demand, enabling anticipatory support mechanisms that intervene before mental workload reaches critical levels. This proactive approach may be more effective than reactive interventions that merely alleviate the consequences of overload after they have emerged.
These advances hold the potential to promote operational efficiency and well-being by mitigating errors, health and safety risks associated with sustained overload. 

\matmethods{
\label{methods}

\subsection*{Participants}
Thirty participants were recruited for the study. Following data-quality control, $25$ participants were retained for EEG analyses, $28$ for body language analyses, and $23$ with complete datasets for brain-body coupling analyses. All participants reported normal or corrected-to-normal vision and normal hearing and no history of neurological or psychiatric disorders. Participants provided written informed consent in accordance with procedures approved by the Comitato Etico Territoriale Regione Liguria and received $25$ euros for participation. Detailed data-quality criteria and sensitivity power analysis are provided in the SI Appendix.

\begin{figure}[t!]
    \centering
    \includegraphics[width=\linewidth]{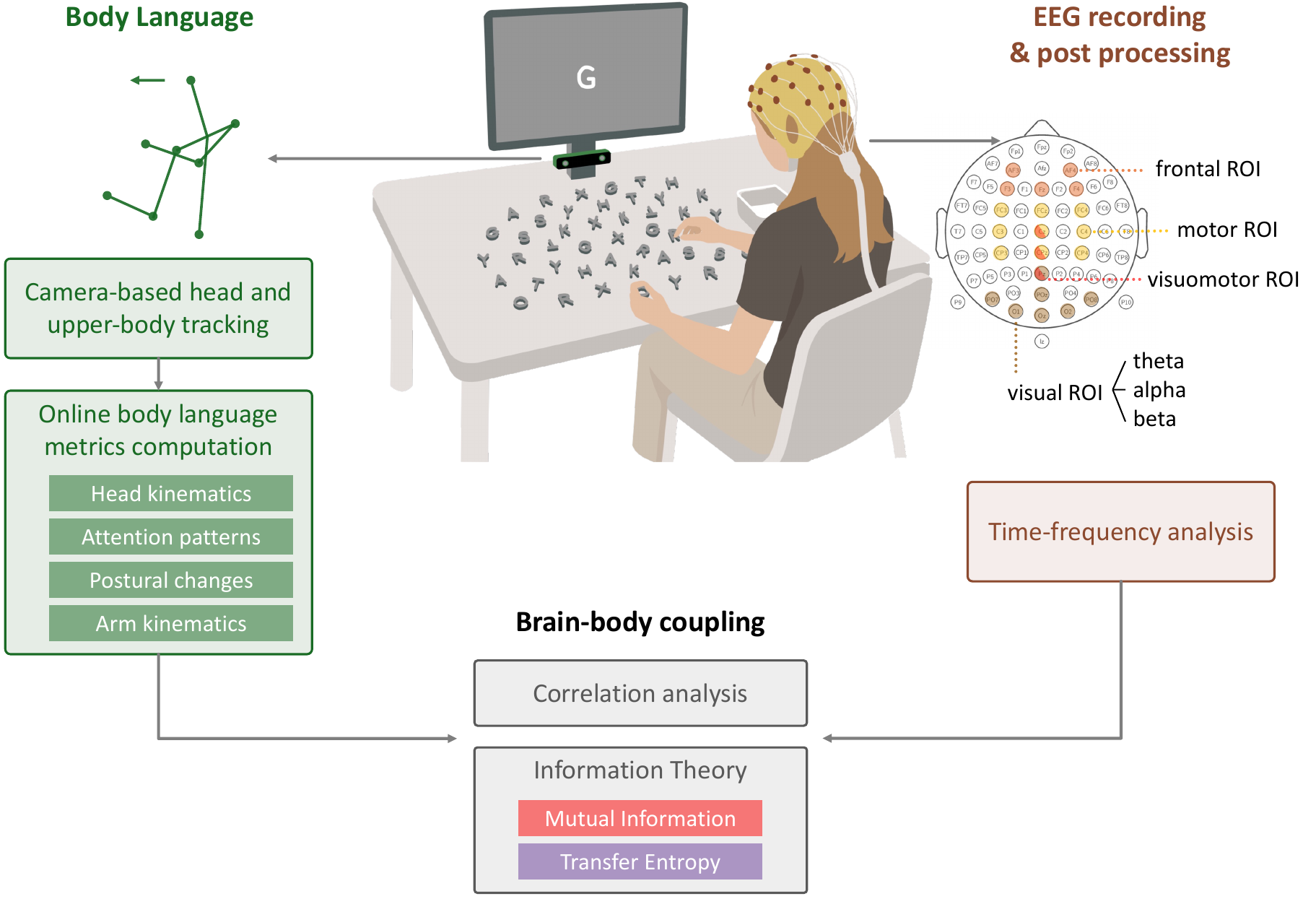}
    \caption{\textbf{Experimental setup for multimodal assessment of perceptual load and brain-body coupling.} Participants performed a physical \textit{visual search} task while neural and behavioural responses were simultaneously acquired. Body-language metrics were extracted online from camera-based head and upper-body tracking. In parallel, EEG activity was recorded and processed offline through time-frequency analysis across predefined regions of interest (ROIs) and frequency bands. Brain-body coupling was then quantified using correlation-based analyses and information-theoretic measures, including Mutual Information and Transfer Entropy, to characterise the relationship and directionality of neural and behavioural dynamics under different perceptual load conditions.}
    \label{fig:exp_protocol}
\end{figure}

\subsection*{Experimental design and task} 
The experiment was designed to investigate neural and spontaneous body-language responses to perceptual load using a physical \textit{visual search} paradigm involving the manipulation of real letter-shaped objects (see \autoref{fig:exp_protocol}). 
Participants were seated in front of a table with the letters and a monitor positioned beyond the workspace. Each trial comprised three sequential phases: \textit{encoding}, during which a target letter was presented on the monitor; \textit{visual search}, during which participants searched for the corresponding physical letter among distractors distributed on the table; and \textit{grasp-and-place}, during which the selected object was picked up and placed in a container. Importantly, perceptual load was manipulated specifically during visual search, while the overall task structure and task-required motor demands were maintained across conditions. This design allowed spontaneous head and upper-body dynamics not required for task completion to emerge naturally.

Perceptual load was manipulated by varying the visual heterogeneity of the distractors while keeping the total number of objects constant. In the \textit{low-load} condition, target letters were presented among visually homogeneous distractors (letter O), facilitating target discrimination. In the \textit{high-load} condition, distractors consisted of heterogeneous letters from the English alphabet, increasing perceptual competition during search. Participants completed $216$ trials organised into $24$ blocks, with $12$ blocks per load condition and $9$ trials per block. \textit{Low}- and \textit{high-load} conditions were administered in separate sessions whose order was randomised and counterbalanced across participants. Participants completed training trials before each session. Further details of the experimental procedure, trial structure, stimulus configuration, and randomisation are provided in the SI Appendix.

\medskip
\subsection*{Data acquisition}
EEG activity and head and upper-body kinematics were recorded simultaneously during task execution. Kinematics were acquired using a front-facing stereo camera and processed online to extract body-language metrics, while EEG was recorded continuously for offline time-frequency analysis. Data streams were synchronised using triggers generated by Psychopy \cite{peirce_psychopy2_2019} and transmitted to both acquisition systems. Subjective workload was assessed after each experimental session.



\subsubsection*{Subjective workload measures} 
Perceived workload was assessed using the NASA Task Load Index (NASA-TLX) \cite{hart1988nasa}, a multidimensional self-report questionnaire evaluating six dimensions: mental demand, physical demand, temporal demand, own performance, effort, and frustration. Participants rated the perceived workload experienced during the previous completion of the cognitive task by selecting a score ranging from $0$ to $100$ for each dimension, with higher scores indicating greater perceived workload. In the present study, the questionnaire was administered in a screen-based format at the end of each experimental session. 

\subsubsection*{EEG acquisition and preprocessing} 

EEG signals were acquired using a $64$-channel BioSemi ActiveTwo system (BioSemi B.V., Amsterdam, The Netherlands), with Ag-AgCl active electrodes placed according to the $10$-$20$ system, at a sampling rate of $1024$ Hz. Raw EEG data were processed using EEGLAB 2024.2 \cite{delorme2004eeglab}. 
Signals were downsampled to $256$ Hz, band-pass filtered between $1$ and $45$ Hz, and re-referenced to the average reference. Preprocessing was performed on continuous data before segmentation into task phases to maximise the amount of data available for artefact identification and independent component analysis (ICA). ICA was performed using the extended Infomax algorithm, and artefactual components were identified by visual inspection supported by ICLabel \cite{pion-tonachini2019iclabel} and subsequently removed. Noisy channels were interpolated after ICA, and residual artefact-contaminated segments were rejected when necessary. EEG data were segmented according to task events only at the analysis stage. Complete preprocessing parameters, artefact-rejection procedures, and data-quality statistics are reported in the SI Appendix.

\subsubsection*{Head and upper-body tracking and body language metrics definition}

Participants were continuously monitored using a front-facing stereo camera (ZED2, Stereolabs). Three-dimensional skeletal kinematics were extracted online using the Stereolabs SDK, providing $25$ anatomical keypoints; analyses were restricted to the upper body, including the pelvis, neck, shoulders, elbows, and wrists. Facial landmarks were additionally extracted from RGB images using MediaPipe Face Mesh and used to estimate head pose through a Perspective-n-Point formulation. Head-pose estimates were temporally smoothed and expressed relative to a subject-specific reference posture acquired during an initial calibration phase. 

From these signals, we derived a set of continuous body-language metrics describing complementary aspects of spontaneous behaviour during task execution. Metrics were organised into four functional categories: \textit{head kinematics}, \textit{attention patterns}, \textit{postural changes}, and \textit{arm kinematics}. Some metrics additionally exploited Shannon entropy to quantify the variability and unpredictability of behavioural signals within temporal windows. In information theory, the entropy of a random variable $X$ is defined as:
\begin{align}
\label{eq:entropy}
    H(X) = - \sum_x p_X(x)\log_2 p_X(x),
\end{align}
which quantifies the uncertainty associated with its possible outcomes \cite{shannon1948mathematical}. Higher values of $H(X)$ indicate a broader and less stereotyped distribution of behavioural states, corresponding to increased variability and informational richness of the signal. 
In the following, the proposed metrics are briefly defined. Precise formulation, implementation, and calibration details are provided in the SI Appendix. 

\paragraph*{a. Head kinematics}
Head kinematics metrics were quantified from the time-resolved 3D position and orientation of the head reference frame and characterised its configuration and exploratory dynamics during the task. \textit{Head tilt} metric quantified vertical head inclination relative to the calibrated reference posture. \textit{Position entropy} and \textit{orientation entropy} quantified the temporal variability of head position and orientation, respectively, using \autoref{eq:entropy}. Head direction was also projected onto the task workspace to characterise visual exploration. From this projection, \textit{gaze entropy} quantified the spatial dispersion of head-directed sampling, \textit{gaze fractal dimension} quantified the geometrical complexity of its trajectory, and \textit{gaze radius} measured its spatial deviation from a reference centre.

\paragraph*{b. Attention patterns}
Attention patterns metrics characterised the distribution of head-directed attention across three task-relevant areas of interest: the instruction monitor, the \textit{visual-search} workspace, and the container used for object placement. 
A continuous attention score quantified the alignment of head orientation with each area while accounting for its spatial extent and viewing distance, as in \cite{lagomarsino_online_2022}. 
From these scores, \textit{focus dispersion} quantified the deviation of head-directed attention from the primary visual-search area; \textit{secondary-task focus} quantified the time spent attending to the position or status
of the upcoming secondary task during trial execution; and \textit{engagement loss} quantified the proportion of trial time during which head orientation was not predominantly directed toward any task-relevant areas.

\paragraph*{c. Postural changes}
Postural metrics characterised deviations of upper-body configuration from the subject-specific neutral posture recorded during calibration. \textit{Forward trunk inclination} quantified sagittal-plane leaning, with larger positive values indicating a more forward-leaning posture, whereas \textit{lateral trunk inclination} quantified the magnitude of trunk deviation from upright posture in the frontal plane, independently of direction.

\paragraph*{d. Arm kinematics}

Arm kinematics metrics characterised spontaneous upper-limb movement during task execution. \textit{Activity level} quantified the amount of upper-body joint displacement within a temporal window relative to each participant's resting-state movement variability, thereby providing a normalised measure of ongoing motor activity. \textit{Self-touching} captured self-directed hand-to-head behaviour and was detected from the proximity between hand and head keypoints.

\subsection*{Data analysis through Information Theory and statistical analysis}

\subsubsection*{Validation of perceptual load manipulation}
For each workload dimension assessed by NASA-TLX, \textit{low} and \textit{high load} conditions were compared using paired-sample Wilcoxon signed-rank tests, which do not assume normality and are appropriate for ordinal or non-normally distributed subjective rating data. To control for multiple comparisons across NASA-TLX subscales, p-values were corrected using the false discovery rate (FDR) procedure \cite{benjamini_controlling_1995}. These analyses were performed to confirm the effectiveness of the workload manipulation at the subjective level.

\subsubsection*{Identification of neural markers of perceptual load with time-frequency EEG analysis}

Time-frequency (TF) analysis was performed separately for the 
\textit{encoding}, \textit{visual search}, and \textit{grasp-and-place} phases using Morlet wavelet convolution implemented in EEGLAB 
\cite{delorme2004eeglab,makeig2004mining2}. For each phase, EEG data were  segmented into $1200$-ms epochs spanning $[-1200,0]$ ms relative to phase offset. Phase-offset locking was adopted to align neural activity to a comparable functional stage across trials while limiting the influence of the substantial variability in task-phase duration, particularly during \textit{visual search}.

TF decomposition was performed between $4$ and $30$ Hz, encompassing theta ($4$-$7$ Hz), alpha ($8$-$12$ Hz), and beta ($13$-$30$ Hz) frequency bands. Power was normalised relative to a temporally stable resting-state baseline and expressed in decibels. Because wavelet estimates near epoch boundaries are affected by edge effects, statistical analyses were restricted to the common interval in which wavelets were fully supported by the data, corresponding approximately to $-780$ to $-420$ ms relative to phase offset. This interval was identical across participants, 
conditions, electrodes, and task phases and therefore captures a sustained neural state preceding phase completion rather than activity over the entire task phase. Complete wavelet and baseline-normalisation parameters are provided in the SI Appendix.

TF activity was analysed within four a priori regions of interest (ROIs) defined on neurophysiological and functional grounds: an occipito-parietal \textit{visual} ROI, a central \textit{motor/grasp} ROI, a medial \textit{visuomotor} ROI, and a \textit{frontal} ROI. TF representations were averaged across the electrodes belonging to each ROI, yielding one ROI-level TF map for each participant, condition, and task phase. The complete electrode composition and supporting references for each ROI are reported in the SI Appendix.

Load-dependent neural markers were identified using nonparametric cluster-based permutation tests \cite{maris_nonparametric_2007}. For each ROI and task phase, paired TF differences between \textit{high-} and \textit{low-load} conditions were evaluated across participants, and temporally and spectrally contiguous points exceeding a two-sided point-wise threshold of $\alpha=0.05$ were grouped into clusters. Cluster mass was defined as the sum of the corresponding $t$ statistics, and statistical significance was assessed against a null distribution obtained through $5000$ within-participant sign-flip permutations using the maximum cluster mass at each permutation. Clusters exceeding the $95^{th}$ percentile of the permutation distribution were considered significant.

\subsubsection*{Body language modulation under perceptual load}
\label{sec:methods:bl}

To assess whether perceptual load modulated spontaneous body language, we compared body language metrics between \textit{low-} and \textit{high-load} conditions. Analyses were performed separately for the three task phases. 

For each participant, condition, metric, and phase, trial-level values were first aggregated into a single subject-level summary statistic, namely the mean across trials. This procedure yielded one value per participant and condition for each metric and phase, thereby avoiding inflation of the sample size by repeated trials.

\textit{Low-} and \textit{high-load} conditions were then compared across participants using either paired-sample t-tests or non-parametric Wilcoxon signed-rank tests, depending on whether the Anderson-Darling test indicated normality of the data distribution, and we then applied FDR correction. Analyses were performed at both the category level,  grouping metrics into one of the four defined categories (head kinematics, attention patterns, postural changes, and arm kinematics), and at the metric level, considering each body language metric separately.  
In the first case, before aggregation, each metric was normalised. For bounded metrics, normalisation was based on their admissible range. For unbounded metrics, empirical limits were estimated across participants and conditions using the $1^\text{st}$ and $99^\text{th}$ percentiles, and values outside this range were clipped to reduce the influence of tracking artefacts and extreme observations. Category-level scores were then computed for each participant, condition and phase as the mean of the normalised metrics belonging to that category.

\subsubsection*{Testing the existence of brain-body coupling}
\label{sec:methods:coupling}

After analysing mean shifts of neural and body-language markers under perceptual load, we investigated whether these two domains are statistically associated. In other words, we tested whether variations in brain activity co-vary with variations in spontaneous body language.

\paragraph*{Correlation-based analysis}
As a first step, we quantified brain-body associations using Pearson's correlation coefficient. 
Formally, given two variables $X$ (i.e., an EEG marker) and $Y$ (i.e., a body-language metric), the Pearson correlation coefficient is defined as:
\begin{align}
    \rho_{XY} = \frac{\mathrm{Cov}(X,Y)}{\sigma_X \sigma_Y} \ \in [-1,1],
\end{align}
where $\mathrm{Cov}(X,Y)$ denotes the covariance between $X$ and $Y$, and $\sigma_X$, $\sigma_Y$ are their standard deviations. This measure can be interpreted geometrically as the cosine of the angle between the two centred variables in a high-dimensional space.

For each participant, condition, phase, and metric, trial-level values were aggregated into subject-level means. Correlations were then computed across participants between EEG and body-language markers separately for \textit{low-} and \textit{high-load} conditions.
Statistical significance of each Pearson correlation was assessed using the standard two-sided test of the null hypothesis $\rho_{XY}=0$. 
To account for multiple EEG-body metric comparisons, $p$ values were corrected using the Benjamini-Hochberg FDR procedure.

This approach provides a global, static estimate of brain-body association at the group level. However, correlation analysis has several limitations. First, it is primarily sensitive to linear relationships and may fail to detect nonlinear or non-monotonic dependencies. Second, when applied on participant means, it reduces the data to a single summary statistic per participant, thereby discarding the metric dynamics. As a result, correlation effectively detects only a portion of the joint distribution between brain and body signals, potentially overlooking richer forms of statistical dependence.

\paragraph*{Information-theoretic analysis}
To overcome these limitations, we complemented correlation analysis with an information-theoretic approach based on Mutual Information (MI). In information theory, dependence between two variables is quantified as a reduction in uncertainty: if knowing one variable improves the prediction of another, then the two variables share information (see representation in \autoref{fig:results_overall}c).
Building on the entropy definition in \autoref{eq:entropy}, 
the MI between two variables $X$ and $Y$ is then defined as:
\begin{align}
\label{eq:mi}
    MI(X;Y) = H(X) - H(X \mid Y) \ \in \mathbb{R}_{>0},
\end{align}
quantifying the reduction in uncertainty about $X$ when $Y$ is known. Equivalently,
\begin{align}
    MI(X;Y) = \sum_{x,y} p_{XY}(x,y)\log_2 \frac{p_{XY}(x,y)}{p_X(x)p_Y(y)}.
\end{align}

MI can be understood as a generalisation of correlation, as it captures any form of statistical dependence, including nonlinear and non-Gaussian interactions, while remaining agnostic to the sign of the relationship.

In contrast to the correlation analysis, MI was computed at the trial level, preserving within-subject variability. For each participant, EEG markers and body-language metrics were treated as paired observations across trials, rather than averaged over the entire experiment. This allowed us to capture co-fluctuations between brain and body signals that would otherwise be lost in subject-level summaries.

Specifically, MI was estimated between EEG activity and body-language metrics using a k-nearest-neighbour estimator (Kraskov-Stögbauer-Grassberger method) for each participant and then analysed at the group level. 

\subsubsection*{Directionality of brain-body coupling}
\label{sec:methods:te}

Static measures such as Pearson correlation and MI quantify whether EEG markers and body-language metrics are statistically related, but they do not indicate the direction of the interaction. To test whether information was preferentially transferred from brain activity to body behaviour, or vice versa, we estimated Transfer Entropy (TE) across trials. 
TE was used as a directed, nonlinear measure of information transfer. For two trial-wise signals $X$ and $Y$, TE from $X$ to $Y$ at lag $L$ quantifies how much the past of $X$ improves prediction of future $Y$, beyond the information already contained in the past of $Y$:
\begin{align}
\label{eq:te}
    \text{TE}_{X \rightarrow Y}(L)
    =
    \text{MI}\left(X_{t-L};Y_t \mid Y_{t-L}\right).
\end{align}
Thus, $\text{TE}_{X \rightarrow Y}(L)=0$ indicates that $X$ provides no additional predictive information about $Y$ beyond $Y$'s own history, whereas positive values indicate directed predictive information transfer from $X$ to $Y$.

For each participant, condition and body-language metric, TE was computed in both directions, from EEG to body language (i.e., $ \text{TE}_{\mathrm{EEG}\rightarrow \mathrm{body}}$) and from body language to EEG (i.e., $\text{TE}_{\mathrm{body}\rightarrow \mathrm{EEG}}$). 
Trial-wise signals were discretised using quantile-based bins, and TE was estimated over a range of trial lags (i.e., $L \in [1,5]$ trials, which represent half the duration of the experiment block). 
For each EEG-body metric pair, the directional coupling index was defined as:
\begin{align}
    \mathrm{DIR}(L)
    =
    \text{TE}_{\mathrm{EEG}\rightarrow \mathrm{body}}(L)
    -
    \text{TE}_{\mathrm{body}\rightarrow \mathrm{EEG}}(L).
\end{align}
Positive values indicate EEG-to-body language dominated coupling, whereas negative values indicate body-to-EEG dominated coupling.
For each participant and body-language metric, we retained the directional index showing the largest asymmetry within this range. This analysis was intended to characterise the predominant direction and timescale of trial-resolved brain-body coupling. 
TE has previously been used to quantify information propagation within and between brains \cite{liu2014new, trendafilov2020tilting}, as well as at the behavioural level to identify leader-follower roles during joint motor actions \cite{takamizawa2019transfer, yao2017multi}. To the best of our knowledge, however, this is the first time that TE has been investigated to quantify the directionality of coupling between neural activity and spontaneous body language and assess whether the information flow is predominantly from EEG to body language or from body language to EEG.

To obtain category-level estimates, $\mathrm{DIR}_{\mathrm{peak}}$ values were averaged across the metrics belonging to each body-language category. Directionality was first assessed within each condition by testing whether category-level $\mathrm{DIR}_{\mathrm{peak}}$ values differed from zero across participants using either paired t-tests or non-parametric Wilcoxon signed-rank tests, depending on whether the Anderson-Darling test indicated normality of the data distribution.
To evaluate whether the directionality of brain-body coupling depended on perceptual load, differences between \textit{low-} and \textit{high-load} conditions were assessed using the same statistical procedure. Multiple comparisons were controlled using FDR correction.  

}

\showmatmethods{}

\dataavail{
The dataset supporting the findings of this study and exemplary MATLAB scripts for data processing, analysis, and visualisation are available at
\url{https://dataverse.iit.it/previewurl.xhtml?token=9833e1ff-ad07-4c0d-a83a-b92cf5ca89c2}. Any additional requests for information can be directed to, and will be fulfilled by, the corresponding authors.}

\acknow{This work has been supported by the Brain and Machines Flagship Programme of the Italian Institute of Technology, and in part by the Italian National Institute for Insurance against Accidents at Work (INAIL) ergoCub Core project and the Italian Ministry of University and Research (MUR) under Fondo Italiano per la Scienza (FIS 3), project EPIC (FIS-2024-02654).}

\showacknow{} 

\vspace{-0.2cm}

\section*{References}
\bibliography{pnas-references}

\end{document}